# Twisting induced giant circular dichroism in actively tunable chiral metasurfaces

**ALEMAYEHU NANA KOYA,[1,*] QING HUO LIU[2,*]**

*[1]Ningbo Institute of Digital Twin, Eastern Institute of Technology, Ningbo, China*
*[2]Ningbo Key Laboratory of Multiphysics EDA, Eastern Institute of Technology, Ningbo, China*
**alemayehu.koya@gmail.com; qhliu@eitech.edu.cn*

## Abstract

Herein, we report on actively tunable chiral dielectric and plasmonic metasurfaces empowered by twisted rectangular nanopillar dimers (NPDs) integrated with ultrathin functional spacers. Introducing geometric twisting to size asymmetric NPD perturbs the out-of-plane symmetry of the meta-atoms, resulting in giant CD amplitude in both dielectric (GaAs) and plasmonic (Au) metasurfaces. The chiroptical responses of the designed metasurfaces are actively tuned by modulating the carrier density and phase transition of the integrated thin film spacers. For a GaAs metasurface placed on amorphous $Sb_2S_3$ spacer, a near-unity CD (> 0.95) and highest transmission dissymmetry factor comparable to the theoretical limit (~1.90) is achieved. Comparative analysis of the CD spectra of GaAs and Au metasurfaces reveals that, the dielectric metasurface can yield giant CD signal with barely tunable resonance whereas its plasmonic counterpart shows broadband CD signal with weaker amplitude and tunable resonance. These findings might find applications in chiroptical sensing.

## [1] Introduction

The ever-growing interest to control the interaction of light with sub-wavelength structures has been revolutionized by recent advancements in artificially engineered planar optical elements [1-3]. In particular, active metasurfaces render unprecedented opportunities to dynamically tailor the phase, amplitude, and polarization of light [4, 5]. In this regard, chiral quasi-bound states in the continuum (quasi-BIC) metasurfaces with broken in-plane and/or out-of-plane symmetry have been crucial for enhancing chiral light-matter interactions [6], i.e., differential interactions of circularly polarized (CP) light with handed structures. However, chiroptical responses of most metasurfaces are either static for dielectric materials [7] or very weak for lossy materials [8], restricting their applicability. Recent studies have suggested that integrating resonant meta-atoms with active materials (such as phase change materials (PCMs), transparent conductive oxides (TCOs), or liquid crystals) can yield dynamically tunable hybrid metasurfaces with novel applications [4, 5].

In this regard, Sha *et. al*. demonstrated that integrating tilted Si nanobars with 30-nm thick antimony trisulphide ($Sb_2S_3$) layer can yield tunable and reversible chirality with CD continuum ranging from -0.947 to +0.958, which is ascribed to the intriguing phase transition properties of the $Sb_2S_3$ spacer [6]. Extension of this work on different material has also demonstrated that integrating thin $Sb_2S_3$ film with perovskite nanobars can result in tunable and giant chiroptical response (CD ~ 0.96) [9]. Similarly, it has also been reported that a hybrid metasurface based on L-shaped meta-atom made from Si and $Ge_2Sb_2Te_5$ (GST) materials can give a dynamically tunable chiroptical responses with pronounced CD amplitude (CD ~ 0.78) [10]. In the same manner, integrating micro-sized Si resonator with atomic thick graphene layer can give rise to tunable chiral metasurface with high-Q terahertz resonances [11]. Nevertheless, these studies mainly focus on active tuning of the chiroptical responses, paying less attention to the materials aspects and spectral signatures of CD resonances. In particular, a comparative study of the spectral characteristics of chiral metasurfaces made of dielectric and plasmonic materials would be of scientific and technological importance [12]. Moreover, to break the mirror symmetry of chiral quasi-BIC metasurfaces, most studies employ either tilting method [6, 7] or height asymmetry [9]. However, introducing geometric twisting [13] as a perturbation method would be beneficial for enhancing the weak CD signals of chiral metallic metasurfaces [8, 14].

This study thus aims at addressing these challenges by designing actively tunable chiral metasurfaces empowered by twisted nanopillar dimers integrated with active film spacers. We demonstrate that strong chiroptical responses in the designed metasurfaces can be induced by perturbing the mirror symmetry of the NPDs via geometric twisting. Moreover, we show that the twisted induced chirality can be dynamically tuned by modulating the carrier densities and phase transitions of active spacers. Furthermore, we perform a comparative study of the CD resonances of dielectric and plasmonic metasurfaces and our findings indicate that there is a trade-off between CD signal enhancement and its resonance shift. Finally, we demonstrate that, for optimized chiral GaAs metasurface integrated with amorphous $Sb_2S_3$ thin-film spacer, a near-unity CD amplitude and highest transmission dissymmetry factor can be achieved.

## [2] Design Concept

Our tunable chiral quasi-BIC metasurface is based on twisted nanopillar dimers integrated with ultrathin active spacers [Fig. 1(a)]. The geometric parameters that define the studied meta-unit (having rectangular lattice spaces of $p_x$ = 700 nm and $p_y$ = 500 nm) are depicted in Fig. 1(b). To induce in-plane asymmetry, the length symmetry of the rectangular NPD is broken as $L$-$\delta$, where $L$ = 164 nm is primitive length of one of the nanopillars and $\delta$ is the in-plane asymmetry parameter. Similarly, to mimic naturally existing chiral structures, we induce handedness in the designed metasurfaces by twisting the nanopillars toward left with respect to the normal, hence the twist angle $\alpha$ is denoted as negative. This breaks mirror symmetry of the meta-atoms and gives rise to enhanced chiroptical responses. The studied nanopillars have fixed widths ($a$ = 128 nm, $b$ = 148 nm) and the dimer gap is $g$ = 10 nm. The height $h$, length asymmetry $\delta$, and twist angle $\alpha$ are changed as study parameters. Furthermore, to attain reconfigurable chiroptical responses of the NPD metasurfaces, we integrated 10 nm-thick active layers as spacers and modulated their carrier densities and phase transitions [15].

The transmission spectra of the chiral metasurfaces were simulated using frequency-domain method of COMSOL Multiphysics with periodic boundary conditions in the x and y directions and perfectly matched layers in the z direction [see Fig. S1]. CP normal plane wave was illuminated on the metasurfaces to acquire the co- and cross-polarized components of transmitted light. The numerical accuracy of simulation results was cross validated by developing equivalent models in WavEDA [16], a 3D electromagnetic and Multiphysics simulation software based on the mixed finite element method. The magnitude of CD spectra of the designed metasurfaces was determined as normalized difference between left-circularly polarized (LCP) and right-circularly polarized (RCP) transmittances [6].

$$CD = \frac{T_{LCP}-T_{RCP}}{T_{LCP}+T_{RCP}} = \frac{(T_{LL}+T_{RL})-(T_{RR}+T_{LR})}{(T_{LL}+T_{RL})+(T_{RR}+T_{LR})} \tag{1}$$

where, $T_{LL}(or\ T_{RR})$ and $T_{RL}(or\ T_{LR})$ , respectively, denote co- and cross-polarized components of transmitted light.

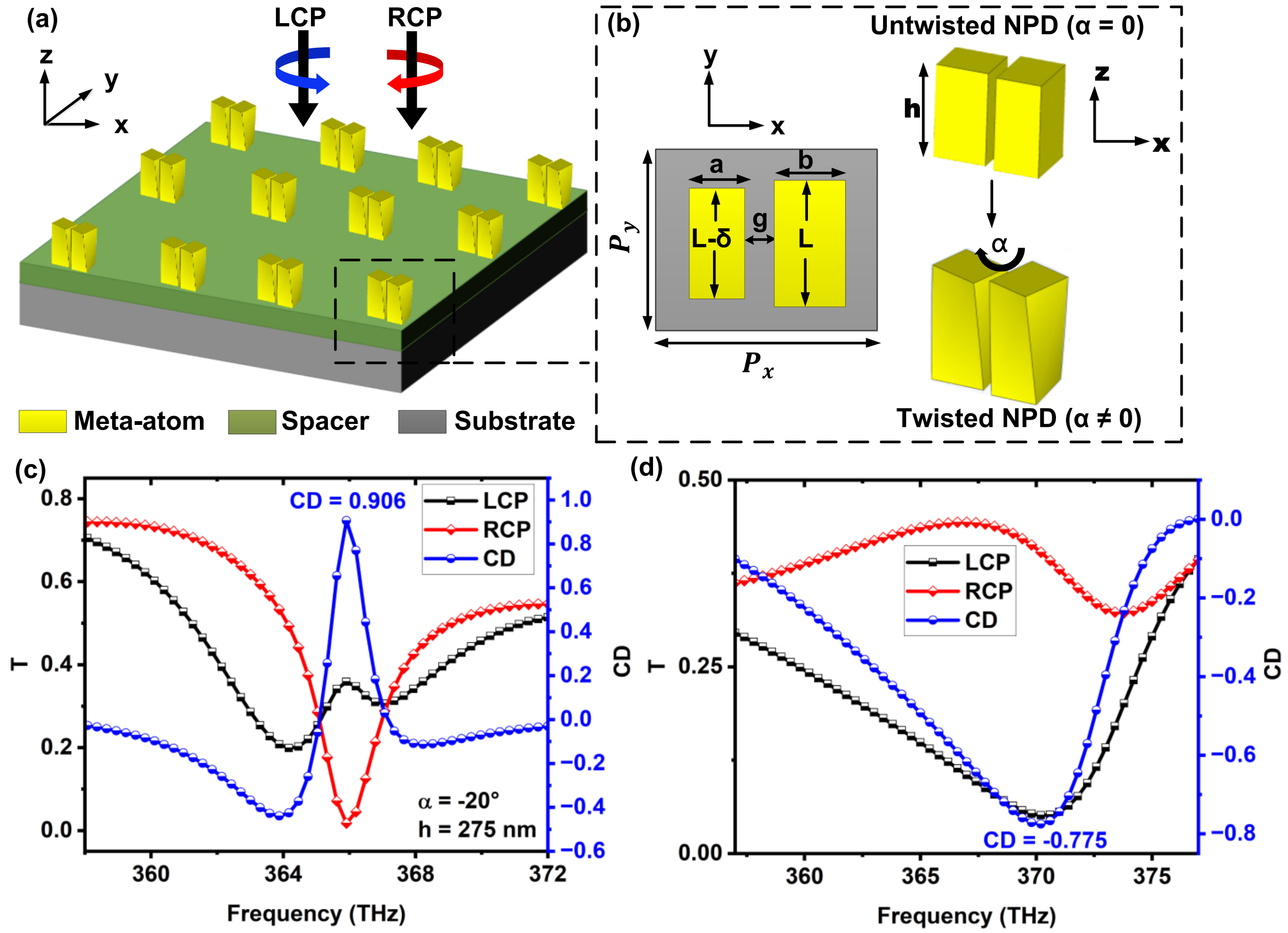

**Fig. 1.** (a) Schematic of the proposed chiral metasurface comprised of twisted nanopillar dimers integrated with ultrathin active spacer and supported by glass substrate (n = 1.51). (b) Geometric parameters of rectangular NPD meta-atoms with broken in-plane and out-of-plane symmetries. (c, d) Transmittances and CD spectra of chiral metasurfaces based on GaAs and Au NPD meta-atoms, respectively.

## [3] Results and Discussion

To explore the effects of materials aspects on chiroptical responses, we developed two meta-atom models made of dielectric and plasmonic materials with same geometric configurations. To this end, we chose GaAs (n = 3.55) as a lossless dielectric material and Au as a dispersive plasmonic material. The Drude fitting parameters of Au taken from experimental report [17] are $\varepsilon_\infty = 1, \omega_p = 1.37 \times 10^{16} rad/s$, and $\gamma = 7.53 \times 10^{14} rad/s$. The transmittance curves and CD resonance of GaAs metasurface obtained from our optimized simulation ($h$ = 275 nm, $\delta$ = 34 nm, and $\alpha$ = -20°) show striking spectral features [Fig. 1(c)]. The LCP curve exhibits a broader, less intense transmittance around 366 THz, with a minimum magnitude of 0.35 whereas the RCP curve has a near-zero transmittance (~ 0.02) around 366 THz, indicating strong blocking of the RCP light by the GaAs metasurface. As a result, its CD resonance shows sharp peak around 366 THz with a maximum value (CD = 0.906). Contrarily, Au NPD metasurface with same geometric parameters sustains broadband resonance [Fig. 1(d)]. The LCP transmittance curve steadily decreases to its lowest point (~ 0.08) at 370 THz and then tends to increase while its RCP transmittance spectrum tends to climb to a broad peak (~ 0.43) around 366 THZ. Consequently, Au metasurface CD curve exhibits broadband resonance (FWHM = 8.857 THz) with strong chiroptical asymmetry at 370 THz (CD ~ -0.775). This implies that, around 370 THz, Au NPD metasurface strongly blocks LCP light while it allows a substantial amount of RCP light to pass through. These results imply that both dielectric and plasmonic metasurface models show distinct chiroptical responses for same meta-atom configurations.

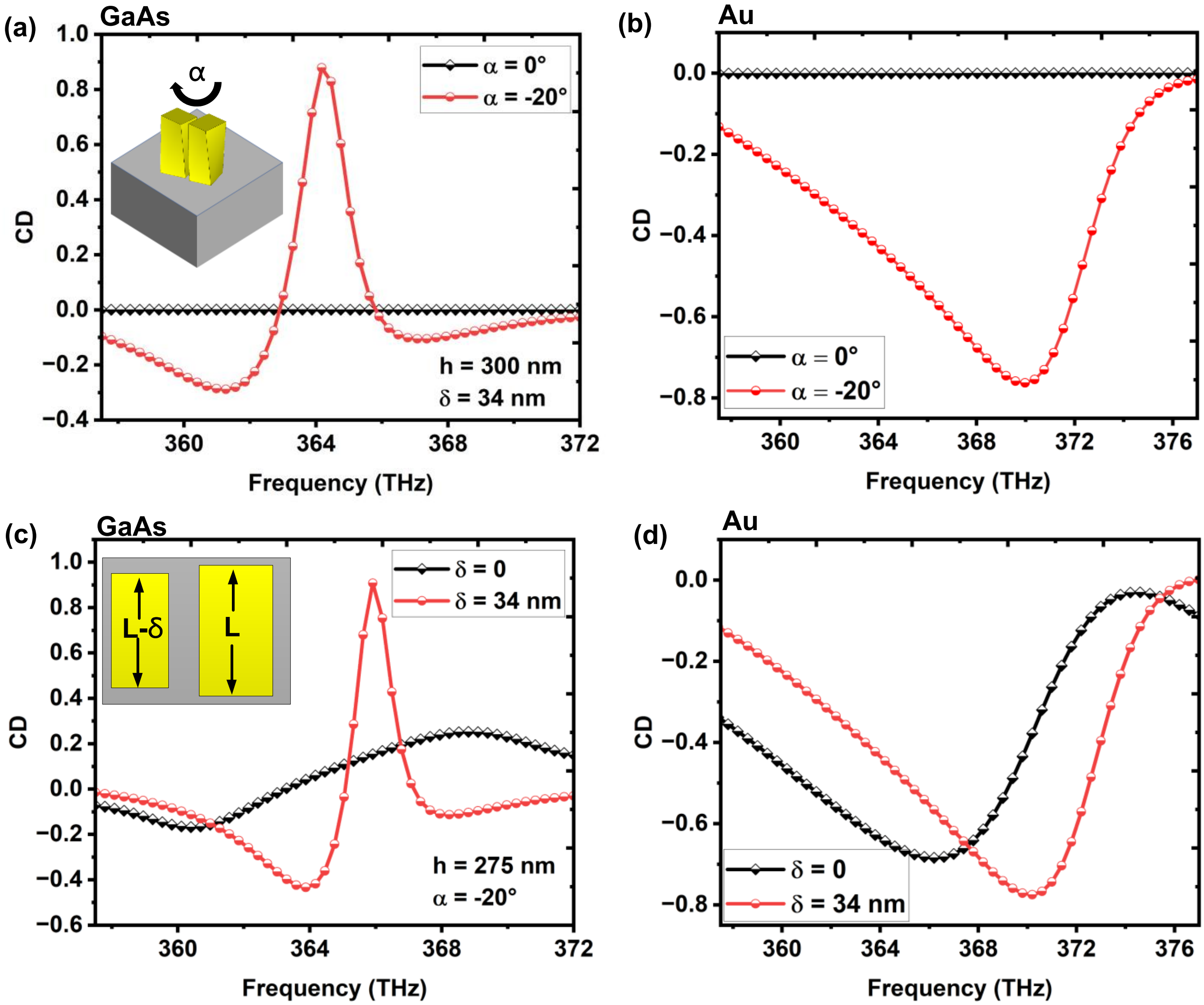

**Fig. 2.** (a, b) Twisting NPD meta-atoms induces out-of-plane asymmetry and gives rise to enhanced CD resonances in both dielectric and plasmonic metasurfaces. (c, d) In-plane symmetry breaking effects on the CD resonances of GaAs and Au metasurfaces.

To uncover the impacts of perturbing the NPD meta-atom symmetry on the chiroptical responses, we fist explore the effects of out-of-plane symmetry breaking on the CD resonances of both dielectric and plasmonic metasurfaces. For fixed length asymmetry ($\delta = 34$ nm), the circular dichroism and transmittances of both metasurfaces are greatly modulated as the out-of-plane symmetry is perturbed via geometric twisting [Figs. 2(a) and 2(b)]. Compared to the achiral metasurfaces based on untwisted NPD meta-atoms (i.e., $\alpha = 0°$), moderate twisting of the nanopillars induces giant CD, where maximum CD amplitude is attained at $\alpha$

= -20° for both metasurface, i.e., CD = 87.9% for GaAs and 76.3% for Au. This value is about 2 times larger than recent works on plasmonic quasi-BIC metasurfaces [14]. Furthermore, as displayed in Fig. S2(a)&(b) for different twist angles, the CD resonance of the dielectric metasurface shows significant blue-shift whereas the plasmonic metasurface CD resonance linewidth tends to broaden as $\alpha$ increases. To uncover the physics behind these observations, we analysed corresponding LCP and RCP transmittances of both metasurfaces [Fig. S2(c)&(d)]. For twisted GaAs NPD metasurface, the magnitude of LCP transmittance increases from 45% to 70.87% and then declines to 37 % as the twist angle increases. The RCP transmittance, however, shows continuous decline (from 35.6 % to 2.4 %) with increase of $\alpha$. On the other hand, while the LCP transmittance of Au NPD metasurface shows constant amplitude, the RCP transmittance exhibits monotonous increase (~ by 21 %) as $\alpha$ increases. These asymmetric transmission characteristics are responsible for the unique CD spectra of both metasurfaces.

Similarly, to further modulate the chiroptical responses of the designed metasurfaces, we also investigate in-plane symmetry breaking effect by introducing length asymmetry to the NPD meta-atoms. For GaAs metasurface, increasing $\delta$ results in a hugely enhanced CD spectra with tunable resonance, attaining highest amplitude (~ 91%) for $\delta$ = 34 nm [Fig. 2(c)]. Nevertheless, the impact of in-plane symmetry breaking is insignificant for Au metasurface, as its CD magnitude shows only 9% increase [Fig. 2(d)]. Overall, for both metasurface models, breaking the in-plane symmetry results in significantly blue-shifted CD resonances and narrowing of the spectral linewidth. To associate these observations with the intrinsic optical properties, we present transmittances of both metasurfaces obtained at different length asymmetry parameters [Fig. S3]. For dielectric metasurface, the RCP transmission amplitude shows sharp decline (from 67 to 1.7 %) whereas the LCP transmittance maintains steady change (from 57.4 to 36 %) as $\delta$ increases, attributing to the giant modulation of the corresponding CD spectra. However, the transmittances of Au metasurface remain unaffected by $\delta$ except for the RCP transmittance, which accounts for the slight change in the CD spectra of the plasmonic metasurface. Finally, we have investigated the impact of right twisting of the GaAs NPD meta-atoms [Fig. S4(a)] and the CD spectra shows remarkable modulation compared to the left twisting induced CD results shown in Fig. 2(a). Moreover, we have also examined the effects of meta-atom height on the chiroptical responses of GaAs metasurface and its CD amplitude attains maximum value for $h$ = 275 nm [Fig. S4(b)].

To demonstrate active modulation of the CD spectra of the designed chiral metasurfaces, we integrate optimized NPD meta-atoms ($h$ = 275 nm, $\alpha$ = -20°, and $\delta$ = 34 nm) with heavily-doped thin-film spacers (with characteristics of AZO and ITO materials) and tune the CD resonances of the hybrid metasurfaces via carrier density modulation [15]. To this end, GaAs metasurface was integrated with AZO thin-film spacer (with $\varepsilon_\infty = 3.45, \Gamma = 2.55 \times 10^{14}$ rad/s) whereas Au metasurface was placed on top of ITO film layer ($\varepsilon_\infty = 4.01, \Gamma = 2.15 \times 10^{14}$rad/s) with equivalent thickness. The dispersion relations of the heavily-doped Drude-like film spacers were modelled with Drude formalism and the corresponding fitting constants were taken from recent report and references therein [15]. Dynamic tuning of the chiroptical responses was carried out by modulating the spacer charge carrier densities from $n = 0.5 \times 10^{21} cm^{-3}$ to $2.5 \times 10^{21} cm^{-3}$. For the GaAs metasurface placed on AZO spacer (with $n = 0.5 \times 10^{21} cm^{-3}$), its CD resonance exhibits prominent peak (CD~ 0.825) around 364.2 THz, which is driven by the large separation between the LCP and RCP transmittances [Fig. 3(a)]. Compared to the GaAs NPD placed on a bare glass substrate, however, AZO spacer-integrated dielectric metasurface shows about 9 % decline in the CD amplitude [compare Fig. 3(a) with Fig. 1(c)]. This can be ascribed to the lossy nature of the AZO spacer as a Drude-like material [15]. In contrast, for the Au metasurface integrated with heavily doped ITO spacer, a broadband CD resonance with a strong negative amplitude (CD ~ -0.71) is observed at 367 THz [Fig. 3(b)]. Nevertheless, compared to the CD spectrum of the Au NPD metasurface placed on a dielectric substrate [Fig. 1(d)], ITO-integrated chiral plasmonic metasurface shows about 5.7% decrease in the CD amplitude, signifying the impacts of Drude-like conducting spacers on the CD spectra modulation of hybrid chiral metasurfaces.

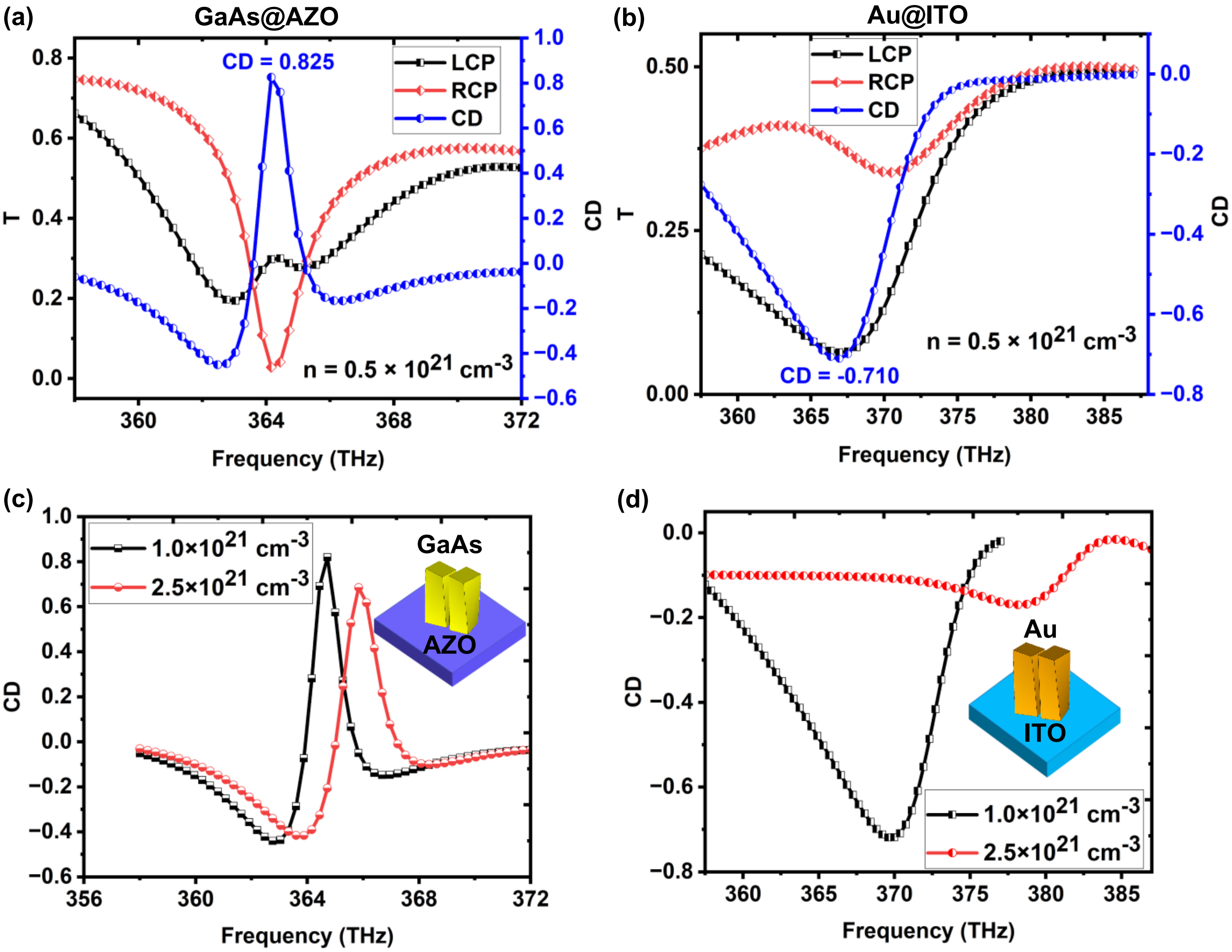

**Fig. 3.** (a, b) Transmittances and CD spectra of GaAs and Au metasurfaces, respectively, integrated with AZO and ITO film spacers. (c, d) Active tuning of the CD spectra of active spacer integrated GaAs and Au metasurfaces through carrier density modulation.

We further modulate the charge concentrations of AZO and ITO spacers and examine their impacts on the resonance shift and linewidth of CD spectra. As displayed in Fig. 3(c), increasing AZO carrier density to $2.5 \times 10^{21} cm^{-3}$ gives rise to a significant decline (about 17%) in the CD intensity of the integrated GaAs metasurface. Similarly, for Au NPD metasurface integrated with ITO spacer, its CD amplitude declines from 71% to 17% for the same carrier density modulation range [Fig. 3(d)]. The sharp decline in the CD magnitude of the hybrid plasmonic metasurface can be attributed to the inherent dissipative nature of both ITO and Au materials [8]. Apart from inducing significant changes in the CD intensity, spacer carrier density modulation has also eminent impacts on the tunability and linewidth of the CD resonances of the hybrid metasurfaces (see Fig. S5(a)&(b)). It can be noticed from the Gaussian fitting analysis results (Fig. S5(c) – (e)) that increasing spacer carrier density results in a small change in the CD resonance shift (~ 1.66 THz blueshift) and slight broadening of the resonance linewidth ($\triangle$FWHM ~ 0.355 THz) for AZO-integrated GaAs metasurface. However, the CD spectrum of Au metasurface manifests significant resonance shift (>11.5 THz blueshift) and spectral narrowing ($\triangle$FWHM > 4.7 THz) as ITO carrier density increases, which can be attributed to the tunable optical properties of Au meta-atoms.

To associate these remarkable changes in the CD spectra of the hybrid metasurfaces with their optical responses, we have also analysed the transmittance amplitudes of both metasurfaces at different spacer carrier concentrations [Fig. S5(f)]. For GaAs metasurface, both LCP and RCP transmittances remain slightly affected as the spacer $n$ increases, implying the small changes observed in the corresponding CD spectra [Fig. 3(c)]. In contrast, the amplitudes of LCP and RCP transmittances of Au metasurface exhibit notable increase as ITO carrier density increases. Particularly, carrier density modulation effect is prominent for $n \geq 1.5 \times 10^{21} cm^{-3}$, where the corresponding CD amplitude [Fig. 3(d)] also shows abrupt decline. These observations underscore the significance of integrating active spacers to modulate the CD resonances of otherwise static metasurfaces [15]. Specifically, with a little cost of CD amplitude, moderate spacer carrier modulation (up to $n = 1.5 \times 10^{21} cm^{-3}$) can yield broadly tunable narrow CD resonance in plasmonic metasurfaces.

Finally, to exploit the phase transition effects of PCMs for active tuning of the designed metasurfaces, we integrate low-loss $Sb_2S_3$ thin-film spacer with resonant GaAs metasurface with optimized NPD meta-atom configurations ($h = 275$ nm, $\alpha = -20°$, and $\delta = 34$ nm). The complex refractive indices of the amorphous (a-$Sb_2S_3$) and crystalline (c-$Sb_2S_3$) phases of the $Sb_2S_3$ thin film were modelled as $\tilde{n} = 2.943 + 0i$ and $\tilde{n} = 3.630 + 0.008i$, respectively [18]. As displayed in Fig. 4(a), the CD spectra of $Sb_2S_3$ integrated GaAs metasurface show enhanced intensity for both phases of the spacer. In particular, as a result of its lossless nature, a-$Sb_2S_3$ integrated GaAs metasurface yields a near-unity CD magnitude (~ 0.952), compared to the c-$Sb_2S_3$ spacer (~ 0.922). For quantitative evaluation of these results, we have also calculated the transmission dissymmetry factor [6] of the designed metasurface as [6]

$$g\ factor = 2 \left[\frac{T_{LCP} - T_{RCP}}{T_{LCP} + T_{RCP}}\right] \tag{2}$$

For a-$Sb_2S_3$ integrated GaAs metasurface, the calculated g factor is about ~1.904 [Fig. 4(b)], which is larger than previously reported chiral quasi-BIC metasurface [6] and comparable to the theoretical limit.

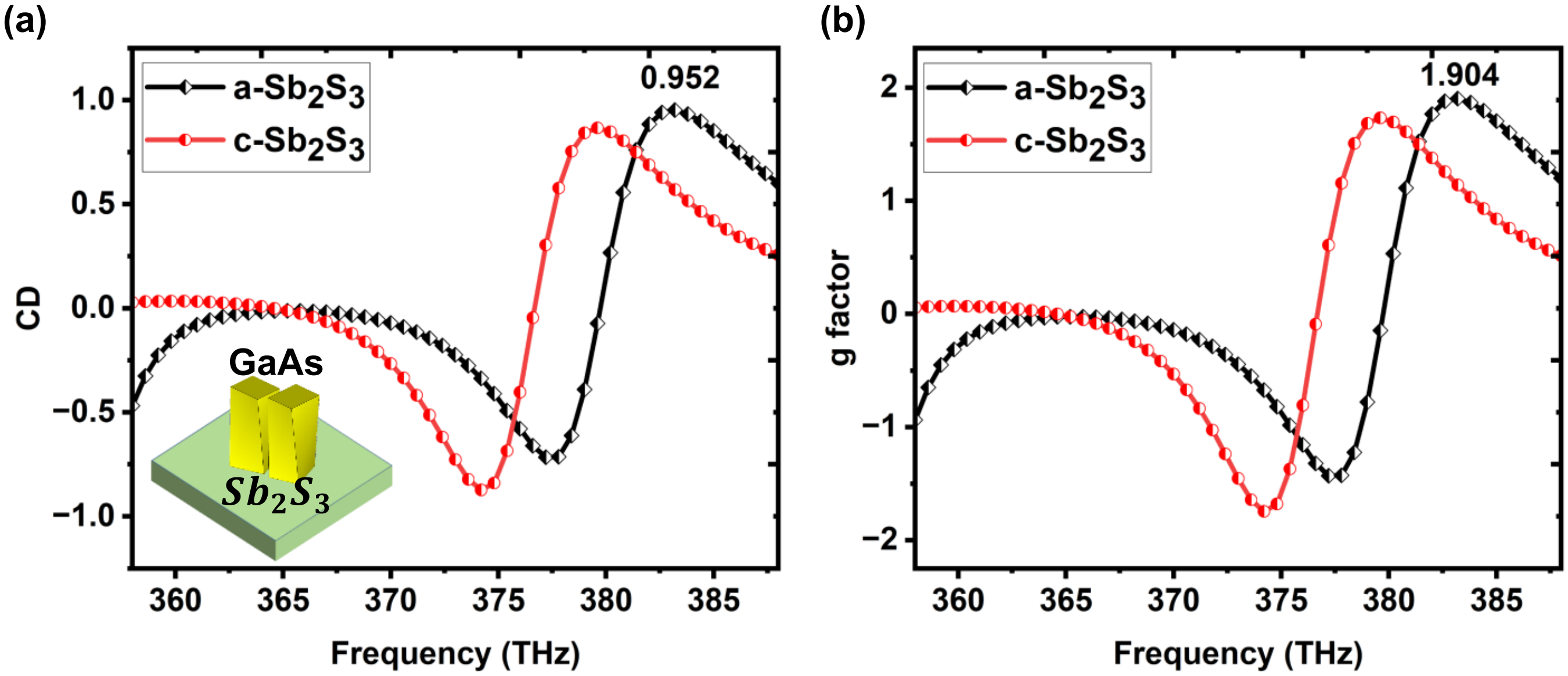

**Fig. 4.** (a) CD spectra of chiral GaAs metasurface integrated with amorphous and crystalline phase $Sb_2S_3$ spacer. (b) Corresponding transmission dissymmetry factor.

# [4] Conclusion

In summary, this study has explored the chiroptical responses of dielectric and plasmonic metasurfaces based on twisted NPD meta-atoms integrated with active thin-film spacers. The CD signals of the designed chiral metasurfaces have been greatly enhanced by introducing geometric twisting to the meta-atoms. Moreover, the chiroptical responses of both dielectric and plasmonic metasurfaces have been actively tuned by exploiting the carrier density modulation of transparent conductive oxides and phase transition effects of phase change material spacers. Detailed analysis of the CD spectral signatures of GaAs and Au metasurfaces revealed that while the dielectric metasurface can give rise to a giant CD signal with static resonance, plasmonic counterpart yields broadband CD spectra with tunable resonance. For optimized chiral dielectric metasurface placed on amorphous $Sb_2S_3$ spacer, a near-unity CD intensity ($> 0.95$) and highest transmission dissymmetry factor ($\sim 1.90$) have been achieved, underscoring the importance of integrating low-loss phase-change materials in modulating the CD resonances of chiral metasurfaces. Compared to the state-of-the-art of chiral quasi-BIC metasurfaces (see Table S1), this study reports novel design concepts and comprehensive chiroptical results encompassing dielectric and plasmonic metasurfaces.

**Funding**. National Natural Science Foundation of China (W2531053), National Key R&D Program of China (2023YFB3002603).

# Supplementary Information

## S1) Cross validation of simulation accuracy: COMSOL vs WavEDA

The computational study was carried out using frequency domain simulation method of Comsol Multiphysics and numerical accuracy of the results was cross validated by developing equivalent models in WavEDA [Fig. S1(a)]. The transmission S-parameters results and transmittance as well as circular dichroism results obtained by two computational methods agree well as shown in Fig. S1(b)-(d). The results are acquired for twisted GaAs nanopillar dimer (with h = 300 nm, $\delta$ = 34 nm, and $\alpha$ = -10°) placed on SiO2 substrate.

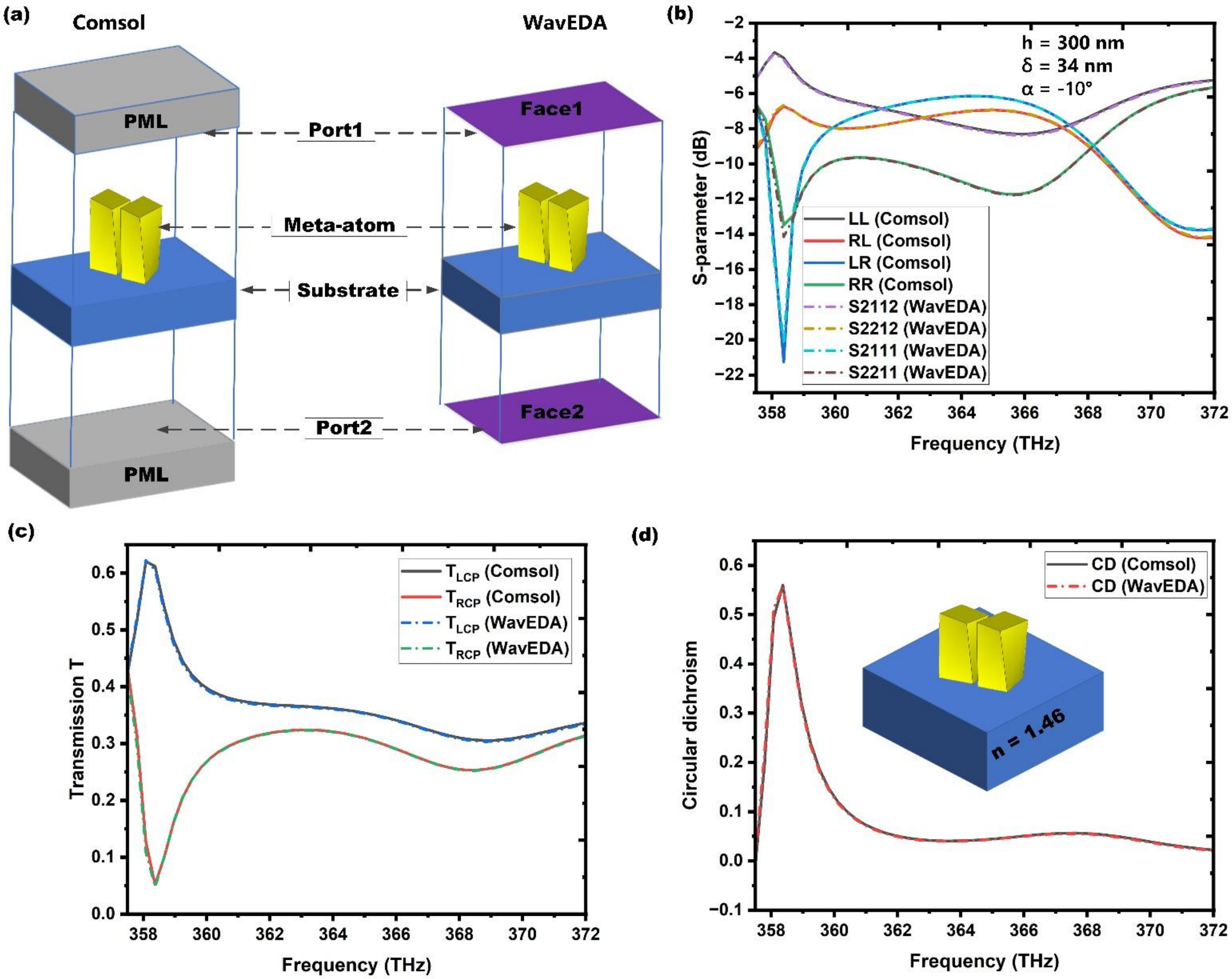

Fig. S1. Comparison of (a) simulation setup, (b) S-parameters, (c) transmittances, and (d) circular dichroism results of GaAs metasurface obtained using Comsol and WavEDA software.

## S2) Out-of-plane symmetry breaking effects

The CD amplitudes of the twisted nanopillar metasurfaces were optimized by breaking the out-of-plane symmetry of rectangular nanopillar dimer meta-atoms. In particular, the mirror symmetry of the NPD meta-atoms were broken by introducing geometric twisting to the nanopillars and the corresponding CD spectra and transmittances are displayed in Fig. S2 for both for GaAs and Au metasurfaces respectively.

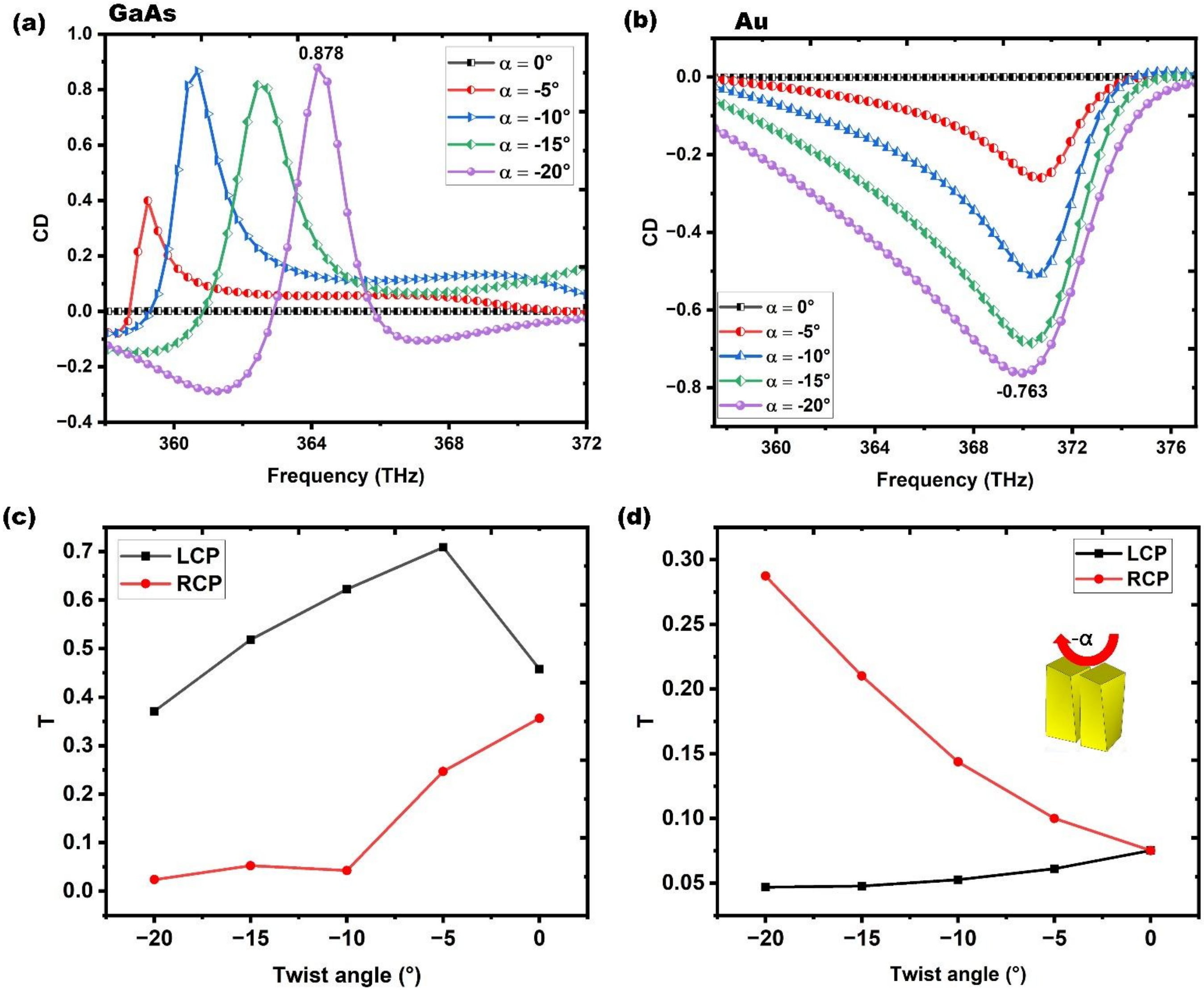

Fig. S2. (a, b) Mirror symmetry breaking effects on the CD amplitudes of GaAs and Au metasurfaces, respectively, supported by glass substrate ($n = 1.51$). (c, d) Corresponding transmittances of GaAs and Au metasurfaces respectively.

## S3) In-plane symmetry breaking effects

The in-plane symmetry of the NPD was broken by introducing length asymmetry to the nanopillars and the length asymmetry factor effects on the CD spectra and transmittances of of GaAs and Au metasurfaces are displayed in Fig. S3.

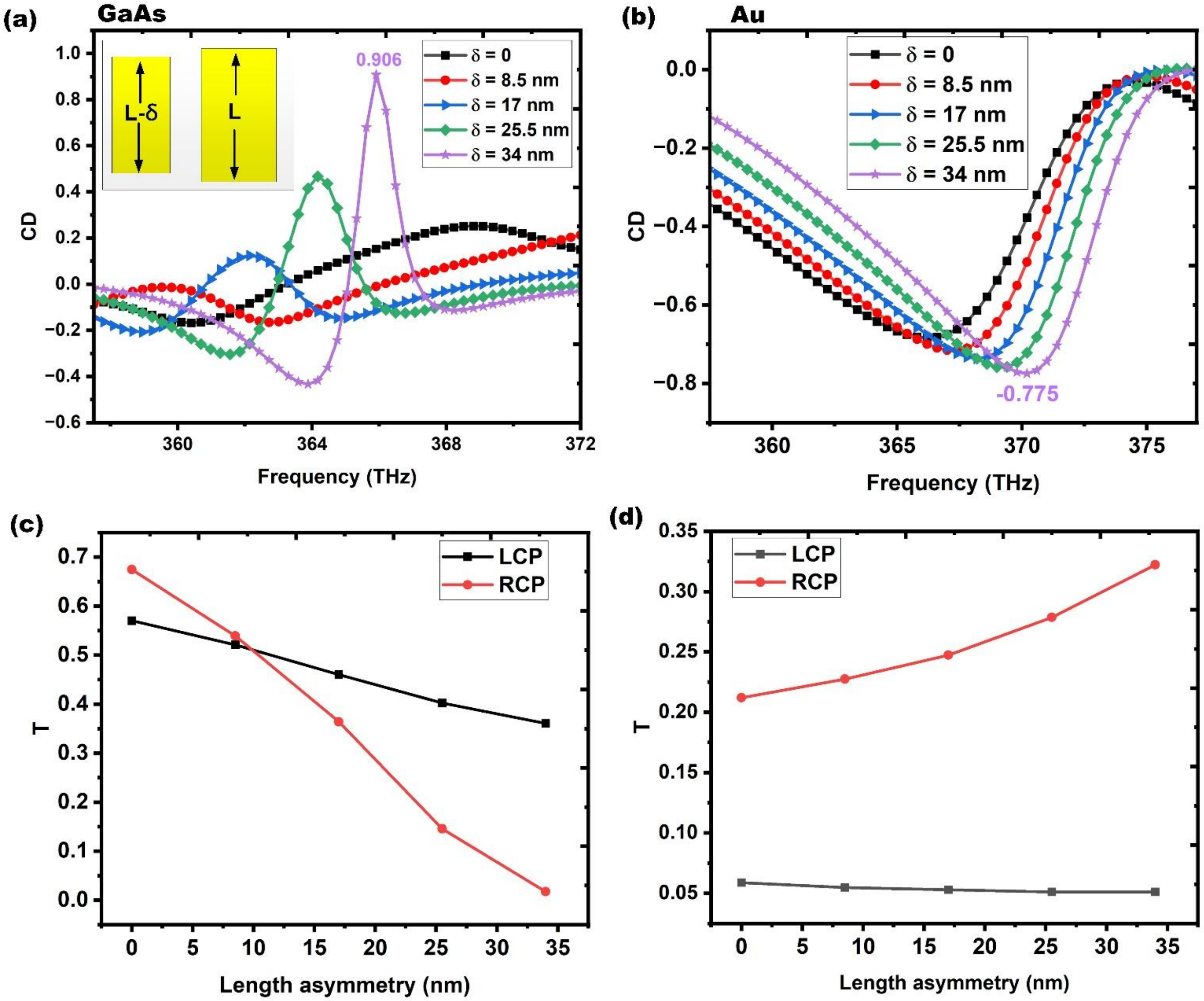

Fig. S3. (a, b) In-plane symmetry breaking effects on the CD amplitudes of GaAs and Au metasurfaces, respectively, supported by glass substrate ($n = 1.51$). (c, d) Corresponding transmittances of GaAs and Au metasurfaces respectively.

# S4) The effects of right twisting and height of nanopillars on the CD spectra

The chiroptical responses of the nanopillar metasurfaces were further optimized by twisting the nanopillars toward right (, i.e., where the twist angle $\alpha$ becomes positive) and the results for right twisted GaAs NPD metasurfaces are displayed in Figure S4(a). Similarly, varying the height of nanopillars results in broadly tunable CD resonances with maximum amplitude of 91% attained for $h = 275$ nm [Fig. S4(b)].

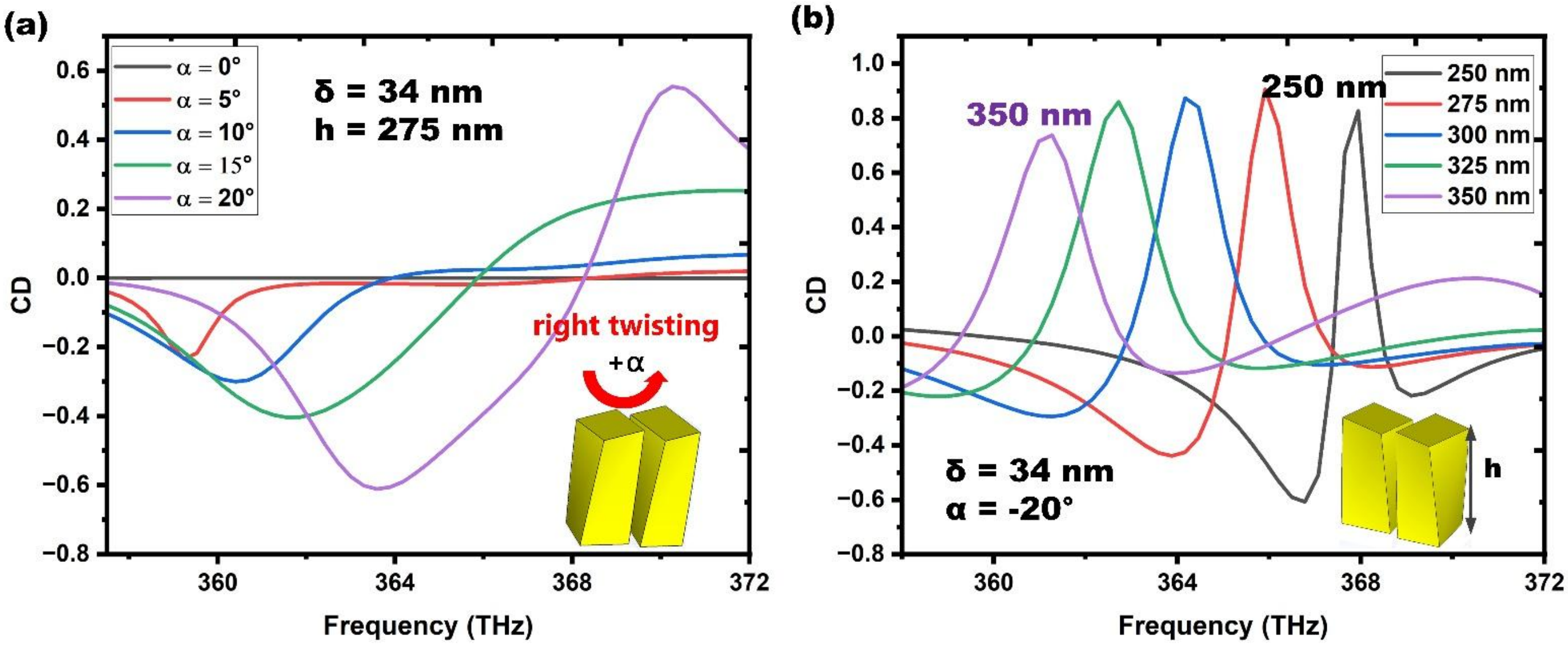

Fig. S4. (a) The effect of right twisting of nanopillar dimer meta-atoms on the CD resonance of GaAs metasurface. (b) The impact of nanopillar height on the CD spectra of GaAs metasurface.

## S5) The effects of spacer carrier density modulation on CD spectral characteristics

The effects of spacer carrier modulation on the CD resonance shift and linewidths of the hybrid metasurfaces shown in Fig. 3(c) & (d) of the main text are determined using the Gaussian fitting formula:

$$y = y_0 + \frac{A}{w\sqrt{\pi/4\ln(2)}} e^{\left[-\frac{4\ln(2)(x-x_c)^2}{w^2}\right]} \tag{S1}$$

where, $y_0$ = base, $x_c$ = center (i.e., CD resonance), A = area, and w = FWHM, which is the linewidth of CD resonance.

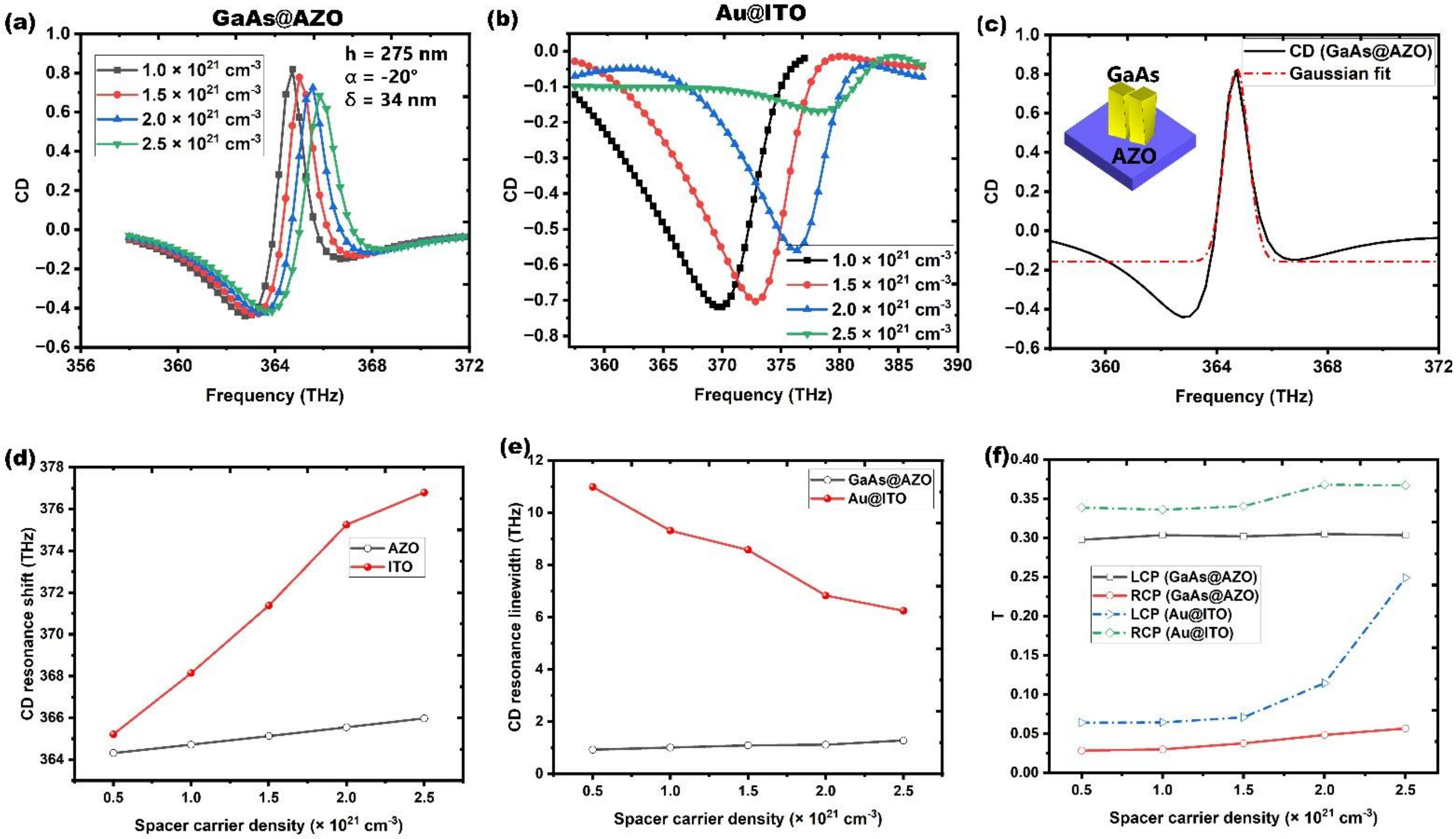

Fig. S5. (a, b) Modulation of the CD resonances of GaAs and Au metasurfaces integrated with AZO and ITO spacers, respectively. (c) Gaussian fitting for the CD resonance of AZO integrated GaAs metasurface (for $n = 1.0 \times 10^{21}\ cm^{-3}$). (d, e) CD resonance shifts and spectral linenwidth variations of GaAs and Au metasurfaces integrated with AZO and ITO spacers, respectively. (f) Transmittance amplitude variation as a function of spacer carrier density.

**Table S1) Comparison of the design concepts and performances of selected chiral quasi-BIC metasurfaces**

| **Meta-atom** | | **Active material** | **Perturbation** | | **CD** | | **Ref.** |
| --- | --- | --- | --- | --- | --- | --- | --- |
| **Design** | Material | | In-plane | Out-of-plane | Magnitude | Tunability | |
| **Nanobar dimer** | Si | $Sb_2S_3$ | rotation | tilting | 0.95 | active | **[6]** |
| **Nanopillar dimer** | GaAs | - | length | tilting | 0.99 | passive | **[7]** |
| **VSRR[a)] dimer** | Au | - | rotation | rotation | 0.67 | passive | **[8]** |
| **Nanobar dimer** | $MAPbI_3$ | $Sb_2S_3$ | rotation | thickness | 0.96 | active | **[9]** |
| **L-shaped resonator** | Si | GST | length | thickness | 0.78 | active | **[10]** |
| **Bar resonator** | Si | Graphene | rotation | - | 0.79 | active | **[11]** |
| **Nanobar dimer** | Au | - | rotation | - | 0.35 | passive | **[14]** |
| **Nanopillar dimer** | Au | ITO | length | twisting | 0.72 | active | **This work** |
| **Nanopillar dimer** | **GaAs** | **$Sb_2S_3$** | **length** | **twisting** | **0.95** | **active** | **This work** |

[a)] vertical split ring resonator